\documentclass[a4paper]{cas-sc}

\usepackage[authoryear]{natbib}

\newcommand{\Msun}{\mathrm{M}_\odot}
\newcommand{\Mearth}{\mathrm{M}_\oplus}
\newcommand{\Rearth}{\mathrm{R}_\oplus}
\newcommand{\Searth}{S_\oplus}
\newcommand{\Teff}{T_\mathrm{eff}}
\newcommand{\Lsun}{\mathrm{L}_\odot}

\begin{document}

\shorttitle{Evolutionary habitable-zone histories of known exoplanets}
\shortauthors{J. Iqbal and A. W. Zubairi}

\title[mode=title]{Evolutionary habitable-zone histories of known exoplanets: pre-main-sequence hot starts and ocean condensation around low-mass stars}

\author[1]{Javed Iqbal}
\author[1]{Ahmed Waqas Zubairi}[orcid=0000-0002-1230-4875]
\cormark[1]
\ead{ahmed.zubairi@ist.edu.pk}

\affiliation[1]{organization={Star and Exoplanet Research Group (SERG), Department of Space Science, Institute of Space Technology},
            city={Islamabad},
            country={Pakistan}}

\cortext[1]{Corresponding author}

\begin{abstract}
The evolving luminosity of a host star changes where its planets lie relative to the habitable zone (HZ). Population studies of HZ residence times have largely excluded M dwarfs and the pre-main-sequence phase. We follow the HZ histories of all 252 planets in the NASA Exoplanet Archive that currently lie within the optimistic HZ of stars of 0.09--1.57~$\Msun$, from an age of 10~Myr and using three stellar grids (PARSEC, MIST, BHAC15). We combine one-dimensional HZ limits with the water condensation limit (WCL), the flux below which a steam atmosphere can condense into an ocean. Of the 252 planets in the optimistic HZ, 168 lie within the conservative HZ. Among these, 95\% of those around M dwarfs (38 of 40) began inside the runaway-greenhouse limit, with a median hot-start duration of 61~Myr, whereas 67\% of F-star and 47\% of G-star planets instead entered the HZ later. Six planets never fall below the WCL in any grid, and two more, including TOI-700~d, lie within 2\% of it. Energy-limited escape implies an upper-limit water loss above one Earth ocean for 89\% of the 45 hot-start planets. Among individual M-dwarf planets, hot-start durations differ by a median of 32\% across the grids; remaining habitable times agree to 2\% between PARSEC and MIST for windows closing in both. Our classifications match an independent FGK catalog for 86\% of 63 common planets (Cohen's $\kappa=0.73$). Stellar evolution, especially the pre-main-sequence phase, is therefore important to the early water histories of known exoplanets.
\end{abstract}

\begin{highlights}
\item Habitable-zone histories of 252 known exoplanets are traced from an age of 10 Myr
\item 95\% of M-dwarf habitable-zone planets began inside the runaway-greenhouse limit
\item Six planets never fall below the water-condensation limit in three stellar grids
\item Hot-start water loss exceeds one Earth ocean for 89\% of 45 planets (upper limit)
\item Hot-start duration varies 32\% across grids; remaining habitable time agrees to 2\%
\end{highlights}


\maketitle

\section{Introduction}
The habitable zone (HZ) is the orbital range around a star where the atmosphere is suitable enough for a planet to maintain liquid water on its surface \citep{Kasting1993,Kopparapu2013}. Its boundaries depend on the stellar flux and spectrum and therefore change as the host star evolves. As a result, a planet that lies within the HZ today may have entered it only recently or may leave it in the future. The time a planet spends within the HZ is therefore a more informative measure of its potential habitability than its present-day position alone \citep{Rushby2013,TuchowWright2020}.

Previous studies have examined this problem in several ways. One approach has been to use stellar evolutionary models to investigate how the HZ changes with time and to define different versions of the continuously habitable zone (CHZ) \citep{Valle2014,Truitt2015,Gallet2017,Truitt2020,TuchowWright2020,TuchowWright2023}. \citet{TuchowWright2023} showed that the identification of a star as a potentially suitable host depends strongly on the adopted CHZ definition. They also highlighted the importance of planets that become habitable only after their formation, which they described as belatedly habitable planets. A second approach has focused on the known exoplanet population. \citet{Rushby2013} estimated HZ lifetimes for seven planets and 27 Kepler candidates, while \citet{Ware2022} examined the probability of a 2-Gyr CHZ for nine planets around stars with masses of 0.5--1.1~$\Msun$. \citet{WareYoung2025} computed a continuous-habitable-zone metric for 164 candidate target stars for the Habitable Worlds Observatory. More recently, \citet{Henry2026} presented an extensive catalog of HZ residence times for 149 planets around FGK stars, combining isochrone-based stellar ages with PARSEC evolutionary tracks and following the HZ from an age of 30~Myr. A third approach has focused on the present-day population of HZ planets, either by cataloging them or by quantifying their occurrence across spectral types, without examining their earlier or future orbital environments \citep[e.g.][]{Pintr2014,Bohl2026}.

Despite this progress, the evolutionary histories of known planets around different stellar types remain incompletely explored. In particular, M dwarfs have received less attention in population-wide studies that follow planets from the pre-main-sequence phase. This is important because M dwarfs host a large fraction of known small temperate planets. The prolonged pre-main-sequence evolution of M dwarfs keeps their luminosities relatively high during the early stages of stellar evolution, placing the HZ farther from the star. Consequently, planets that lie within the HZ today may have received much higher stellar fluxes during their first tens to hundreds of millions of years \citep{RamirezKaltenegger2014,LugerBarnes2015}.

Such early conditions can have important consequences for planetary water. Under a runaway-greenhouse climate, water remains in the atmosphere as vapour and can reach the upper atmosphere, where it may be broken apart by stellar radiation. The resulting hydrogen can escape into space, potentially removing large amounts of planetary water \citep{Kulikov2006,LugerBarnes2015,TianIda2015,Bolmont2017}. Although these studies demonstrate the potential severity of early water loss, most have focused on idealized planets or individual systems rather than the wider population of known exoplanets.

Two additional factors are important when examining these early conditions. First, a planet that initially receives a high stellar flux may retain its water in the form of atmospheric vapour rather than forming a surface ocean. Ocean formation becomes possible only after the steam atmosphere cools and condenses. Three-dimensional climate simulations indicate that the stellar flux required to condense an ocean is substantially lower than the flux at which an existing ocean can remain stable \citep{Turbet2021,Turbet2023}. \citet{Turbet2023} defined this threshold as the water condensation limit (WCL). Therefore, determining whether a planet could have formed a primordial ocean requires following its stellar flux throughout its evolutionary history, rather than considering only its present-day position or its position at the zero-age main sequence (ZAMS).

Second, stellar evolutionary models do not always predict the same luminosity evolution, particularly for low-mass stars during the pre-main-sequence phase \citep{Feiden2016,Somers2020,TuchowWright2022}. The adopted climate model also affects the location of the inner HZ boundary. In particular, planetary rotation and atmospheric circulation can shift this boundary relative to the limits derived from one-dimensional climate models \citep{Yang2014,Kopparapu2016,Kopparapu2017}. \citet{WareYoung2025} identified comparisons between stellar evolutionary grids and climate prescriptions as important steps towards improving estimates of habitable lifetimes.

In this study, we investigate the HZ histories of 252 known planets in the NASA Exoplanet Archive that currently lie within the optimistic HZ of main-sequence F, G, K and M stars. Of these, 168 are also within the conservative HZ. We follow their evolution from an age of 10~Myr using three stellar evolutionary grids: PARSEC, MIST and BHAC15 (Table~\ref{tab:grids}). Our analysis addresses four main questions: (i) how did the habitable window of each planet begin, and when is it expected to end? (ii) When could a planet first have formed a surface ocean from its primordial water? (iii) How much water could have been lost during an initial hot-start phase? (iv) How sensitive are these results to the choice of stellar evolutionary model and the adopted inner HZ boundary?

We also compare our classifications with the independent catalog of \citet{Henry2026} for 63 planets in common and examine the planets discussed by \citet{Turbet2023}. Section~\ref{sec:methods} describes the planet sample and methods. Section~\ref{sec:results} presents the results, including HZ histories, ocean condensation and estimated water loss. Section~\ref{sec:discussion} discusses the results in relation to previous studies, their implications and the limitations of our approach. Section~\ref{sec:conclusions} summarizes the main conclusions.

\section{Data and methods}\label{sec:methods}

\subsection{Planet sample and selection criteria}
We obtained the planet parameters from the Planetary Systems table of the NASA Exoplanet Archive \citep{Akeson2013,Christiansen2025}, downloaded on 30 November 2026. For each planet, we adopted the default parameter set and used values from alternative parameter sets to fill missing entries, giving priority to the most recent publication. Measurements reported only as upper or lower limits, such as the mass limit for LP~890-9~c, were treated as missing. When the stellar luminosity was unavailable, we calculated it from the stellar radius and effective temperature using
\begin{equation}
\frac{L}{\Lsun}=\left(\frac{R_\star}{\mathrm{R}_\odot}\right)^{2}\left(\frac{\Teff}{5772\,\mathrm{K}}\right)^{4}.
\label{eq:lum}
\end{equation}
Similarly, when the semi-major axis, $a$, was unavailable, we calculated it from the orbital period using Kepler's third law. We then calculated the present-day instellation (the stellar flux received per unit area, in units of the solar flux at Earth), assuming a circular orbit, as
\begin{equation}
\frac{S_0}{\Searth}=\frac{L}{\Lsun}\left(\frac{a}{1\,\mathrm{au}}\right)^{-2}.
\label{eq:s0}
\end{equation}
For the 110 planets with instellation values listed in the archive, our calculated values agree with the published values to a median ratio of 1.001.

We selected planets that currently lie between the recent-Venus and early-Mars limits of \citet{Kopparapu2014}, which define the optimistic HZ. We restricted the host stars to masses of 0.085--1.6~$\Msun$ and effective temperatures of 2500--7200~K. Planets identified as controversial in the archive were excluded. The HZ relations of \citet{Kopparapu2014} are calibrated for effective temperatures between 2600 and 7200~K. The four TRAPPIST-1 planets, whose host has an effective temperature of 2566~K, therefore require a small extrapolation and are flagged accordingly.

The final sample contains 252 planets orbiting stars with masses of 0.09--1.57~$\Msun$ and effective temperatures of 2566--6557~K. These include 23 planets around F stars ($\Teff\geq6000$~K), 108 around G stars ($5200\leq\Teff<6000$~K), 56 around K stars ($3900\leq\Teff<5200$~K) and 65 around M dwarfs ($\Teff<3900$~K). Of the 252 planets, 72 are classified as small planets ($R_p<2.5\,\Rearth$, or $M_p<10\,\Mearth$ when no radius measurement is available), while 208 orbit single stars. Their distribution relative to the HZ boundaries is shown in Fig.~\ref{fig:Asample}. The sample also includes giant planets. We retain them because the HZ classification depends on the planet's orbital position and can also be applied to a potentially habitable moon orbiting such a planet. However, our discussion of planetary habitability and water retention focuses primarily on the small planets.

\subsection{Stellar evolutionary grids}
We used three stellar evolutionary grids, summarized in Table~\ref{tab:grids}. PARSEC v1.2S \citep{Bressan2012}, which provides nine metallicity values, is our baseline model. We compared its results with the solar-metallicity tracks of \citet[][hereafter BHAC15]{Baraffe2015} and MIST v1.2 \citep{Dotter2016,Choi2016}, which provides five metallicity values. All three grids include the pre-main-sequence phase. We resampled the evolutionary tracks onto a common grid of 2600 logarithmically spaced ages, covering 0.1~Myr to 30~Gyr. Each track was truncated at the tip of the red-giant branch.

For each planet, we calculated the quantities described in Section~\ref{sec:windows} using the tracks that bracket the host star's mass and metallicity, and interpolated the resulting quantities in $\log M_\star$ and $\log Z$. For PARSEC and MIST, which provide several metallicities, this is a bilinear interpolation in mass and metallicity using the four bracketing tracks; for BHAC15, which is available only at solar metallicity, it reduces to an interpolation in stellar mass between the two bracketing tracks. We interpolated the calculated quantities rather than the evolutionary tracks themselves to avoid smoothing over rapid changes during short evolutionary phases.

For hosts lying up to 3\% outside the mass range covered by a grid, we used the nearest available boundary track; in PARSEC this boundary substitution affects only the four TRAPPIST-1 planets, whose host lies 0.2\% below the lowest grid mass. MIST does not include stars below 0.10~$\Msun$ and therefore does not cover the TRAPPIST-1 system. We verified that the interpolated window quantities agree with calculations performed directly on the nearest single track to a median of 1\% in both hot-start duration and HZ-entry age for a representative set of M-dwarf hosts.

\begin{table}
\centering
\caption{Stellar evolutionary grids used in this study, in order of publication. The baseline grid (PARSEC) is highlighted.}\label{tab:grids}
\begin{tabular}{lllll}
\toprule
Grid & Role & Masses ($\Msun$) & Metallicity & Reference \\
\midrule
\rowcolor{gray!18}\textbf{PARSEC v1.2S} & \textbf{Baseline} & \textbf{0.09--1.95} & \textbf{\textit{Z} = 0.004--0.04 (9 values)} & \textbf{\citet{Bressan2012}} \\
BHAC15 & Comparison & 0.07--1.40 & Solar only & \citet{Baraffe2015} \\
MIST v1.2 ($v/v_\mathrm{crit}=0$) & Comparison & 0.10--1.65 & [Fe/H] $=-0.50$ to $+0.50$ (5 values) & \citet{Choi2016} \\
\bottomrule
\end{tabular}
\end{table}

\subsection{Stellar ages and luminosity anchoring}\label{sec:anchor}
For host stars with masses of at least 0.7~$\Msun$ (171 planets), we estimated the present age by identifying the point at which each evolutionary track reaches the observed stellar luminosity on the main sequence or subgiant branch. For 26 planets, the observed host luminosity is lower than the zero-age main-sequence luminosity predicted by the corresponding track. In these cases, we assigned the ZAMS age as the present age and flagged the systems. For stars below 0.7~$\Msun$, the luminosity changes too slowly during the main sequence to provide a reliable age estimate. We therefore adopted the age listed in the archive when available (33 planets) and assumed an age of 5~Gyr for the remaining 48 planets.

After determining the present age, we anchored each evolutionary track to the observed properties of its host star. The instellation at an age $t$ is then calculated as
\begin{equation}
S(t)=S_0\,\frac{L(t)}{L(t_\mathrm{now})},
\label{eq:anchor}
\end{equation}
where $t_\mathrm{now}$ is the present age. We also scaled the model effective temperature according to
\begin{equation}
\Teff(t)=T_\mathrm{eff}^\mathrm{model}(t)\,\frac{T_\mathrm{eff}^\mathrm{obs}}{T_\mathrm{eff}^\mathrm{model}(t_\mathrm{now})}.
\label{eq:teff}
\end{equation}
This anchoring procedure ensures that the evolutionary calculations reproduce the observed stellar luminosity at the present age and reduces systematic differences between the model predictions and the measured stellar properties.

\subsection{Habitable-zone boundaries and window classification}\label{sec:windows}
We adopted the conservative and optimistic HZ boundaries which are defined by the runaway-greenhouse and maximum-greenhouse limits and recent-Venus and early-Mars limits \citep{Kopparapu2014}. The runaway-greenhouse limit also depends on planetary mass. We accounted for this dependence by fitting a linear relation in $\log M_p$ to the coefficient sets provided by \citet{Kopparapu2014} for planet masses of 0.1, 1 and 5~$\Mearth$. We evaluated this relation using the measured planetary mass, adopting 1~$\Mearth$ when no mass measurement was available, and restricted it to the calibrated range 0.1--5~$\Mearth$, applying the 5~$\Mearth$ coefficients to any more massive planet, including the giant planets retained in the sample.

We assumed that all planets had formed by an age of $t_\mathrm{form}=10$~Myr. We define the habitable window as the continuous interval within the HZ that includes the present day. Based on the planet's position at the assumed formation time, we assigned each system to one of three evolutionary classes. A planet is classified as \emph{habitable from formation} if it already lies within the HZ at $t_\mathrm{form}$. It is classified as a \emph{hot start} if it initially lies inside the inner HZ boundary and enters the HZ later as its host star contracts and its luminosity decreases. A planet is classified as a \emph{cold start} if it initially lies beyond the outer HZ boundary and enters the HZ later as its host star becomes more luminous. These classifications correspond to the `Continuous', `Desiccated' and `Cold Start' categories used by \citet{Henry2026}, respectively. We use \emph{hot start} here as an operational classification based on a planet's position relative to the evolving HZ, and it should not be confused with the hot-start initial thermal states used in planet-formation and interior-evolution models.

For hot-start planets, we define the hot-start duration as the time between formation and entry into the HZ, during which the planet remains inside the inner HZ boundary. The remaining habitable time is the interval between the present age and the end of the planet's current habitable window. If a window remains open at the end of the evolutionary track, which extends to approximately 30~Gyr for low-mass stars, we classify it as open. All estimates of future habitable times are model predictions.

\subsection{Water condensation limit and primordial oceans}\label{sec:wcl}
A planet that receives stellar flux above the runaway-greenhouse limit after formation is expected to retain much of its water as atmospheric vapour. A surface ocean can form only when the stellar flux decreases sufficiently for the steam atmosphere to condense. \citet{Turbet2023} defined this threshold as the water condensation limit (WCL), using a three-dimensional climate model for Earth-mass planets with steam-dominated atmospheres. Because this calibration assumes Earth-mass planets, applying the same threshold to the more massive planets in Table~\ref{tab:wcl} is an extrapolation, which we revisit in Section~\ref{sec:discussion}. Their WCL is approximately 0.065~$\Searth$ lower than the inner HZ boundary calculated by \citet{Kopparapu2013}. We interpolated the tabulated WCL values as a function of stellar effective temperature. These values increase from 0.772~$\Searth$ at 2300~K to 1.008~$\Searth$ at 6500~K.

\citet{Turbet2023} compared the WCL with the stellar flux received by each planet at the ZAMS using BHAC15 evolutionary tracks. In this study, we extend that approach by following the stellar flux, $S(t)$, and effective temperature, $\Teff(t)$, throughout the evolution of each anchored stellar track. We define the condensation age, $t_\mathrm{cond}$, as the first age after planet formation at which
\begin{equation}
S(t_\mathrm{cond})<S_\mathrm{WCL}\left[\Teff(t_\mathrm{cond})\right].
\label{eq:wcl}
\end{equation}
For each stellar grid, we calculated the minimum value of $S(t)/S_\mathrm{WCL}$ after planet formation. A planet with a minimum ratio of 1 or greater never reaches the WCL in our calculations and therefore cannot condense a primordial ocean within this framework.

\subsection{Energy-limited atmospheric escape}\label{sec:xuv}
We estimated the potential hydrogen loss during the hot-start phase using the energy-limited atmospheric escape model \citep{Watson1981,Erkaev2007}:
\begin{equation}
\dot{M}_\mathrm{H}=\frac{\epsilon\,\pi R_p^{3}\,F_\mathrm{XUV}}{G\,M_p}.
\label{eq:escape}
\end{equation}
We integrated the escape rate over the period during which the planet receives a stellar flux above the runaway-greenhouse limit. Here, $\epsilon$ represents the atmospheric heating efficiency, $R_p$ and $M_p$ are the planetary radius and mass, $F_\mathrm{XUV}$ is the incident XUV (X-ray and extreme-ultraviolet) flux, and $G$ is the gravitational constant.

We adopted a baseline heating efficiency of $\epsilon=0.15$ and tested values between 0.05 and 0.30. We assumed that the stellar XUV luminosity remains saturated until a characteristic time, $t_\mathrm{sat}$, after which it declines according to
\begin{equation}
L_\mathrm{XUV}(t)=10^{-3}\,L_\mathrm{bol}(t)\,\min\left[1,\left(\frac{t}{t_\mathrm{sat}}\right)^{-1.23}\right],
\label{eq:xuv}
\end{equation}
following \citet{Ribas2005} and \citet{LugerBarnes2015}. We adopted saturation times of 0.47~Gyr for M0--M2 dwarfs ($\Teff\geq3600$~K) and 2.1~Gyr for later M dwarfs, based on the activity--age relations of \citet{Engle2024}. For FGK stars, we adopted a saturation time of 0.1~Gyr \citep{Ribas2005}.

We express the estimated losses in units of Earth's ocean mass of hydrogen ($1.55\times10^{20}$~kg). When only the planetary mass or radius is available, we estimated the missing quantity using
\begin{equation}
\frac{R_p}{\Rearth}=\left(\frac{M_p}{\Mearth}\right)^{0.27},
\label{eq:mr}
\end{equation}
or its inverse. This relation is close to the terrestrial mass--radius relation presented by \citet{ChenKipping2017}. Only four of the 45 hot-start planets have measurements of both mass and radius. The estimated water losses should be treated as upper limits because the model does not account for oxygen drag, diffusion limits or the finite initial water inventory.

\subsection{Uncertainty propagation and sensitivity tests}\label{sec:tests}
We estimated the effects of uncertainties in stellar mass and metallicity ([Fe/H]) using 50 Monte Carlo realizations for each planet. When the archive did not provide measurement uncertainties, we assumed a 5\% uncertainty in stellar mass and 0.1~dex in [Fe/H]. We report the relative uncertainty as half the difference between the 84th and 16th percentiles divided by the median, and we verified that this median is stable to within 2\% between 50 and 400 realizations. This Monte Carlo captures the observational uncertainty arising from the stellar mass and metallicity only. The differences between stellar grids (Section~\ref{sec:res_models}) and the assumption-driven tests described below are separate sources of uncertainty, and for the hot-start quantities they are larger.

We also examined how the choice of inner HZ boundary affects the results. For this purpose, we multiplied the baseline inner-edge stellar flux by factors of 0.92, 1.15 and 1.30. The factor of 0.92 approximately represents the lower flux associated with the WCL relative to the one-dimensional inner HZ limit. The factors above unity represent higher inner-edge fluxes found in three-dimensional climate simulations of slowly rotating and synchronously rotating planets. \citet{Yang2014} reported inner-edge fluxes approaching twice the one-dimensional values, while \citet{Kopparapu2016} found values up to 25\% lower than those of \citet{Yang2014} for faster-rotating planets around mid-to-late M dwarfs. These factors are intended as illustrative tests rather than strict limits. Finally, we tested the effects of changing the assumed planet formation time to 3 and 30~Myr, using the orbit-averaged stellar flux $S_0/\sqrt{1-e^{2}}$ for eccentric orbits, removing individual tracks from the stellar grids and changing the age resolution.

\subsection{Validation against Henry et al. (2026)}\label{sec:henrym}
\citet{Henry2026} derived stellar ages, masses and metallicities for FGK hosts and followed the evolution of the optimistic HZ from an age of 30~Myr using PARSEC v1.2S. We selected the 63 planets common to their catalog that have narrow, approximately Gaussian stellar-age posteriors.

For these planets, we recalculated the habitable-window classifications and the time spent in the HZ up to the present age using our analysis pipeline. To make the comparison consistent, we adopted their stellar ages, masses and metallicities, used a runaway-greenhouse limit for a 1~$\Mearth$ planet and set the formation time to 30~Myr. We quantified the agreement between the two classifications using Cohen's $\kappa$ statistic \citep{Cohen1960}.

\section{Results}\label{sec:results}
We first examine how the habitable-window classifications and durations vary with the spectral type of the host star (Sections~\ref{sec:res_classes} and \ref{sec:res_hot}). We then assess the influence of the stellar evolutionary models and compare our results with the independent catalog of \citet{Henry2026} (Sections~\ref{sec:res_models} and \ref{sec:res_valid}). Finally, we use the evolutionary histories to investigate primordial ocean condensation and potential water loss before examining the effects of different climate prescriptions and other assumptions (Sections~\ref{sec:res_wcl}--\ref{sec:res_robust}).

\subsection{Habitable-window classes across spectral types}\label{sec:res_classes}
\begin{figure}
\centering
\includegraphics[width=\textwidth]{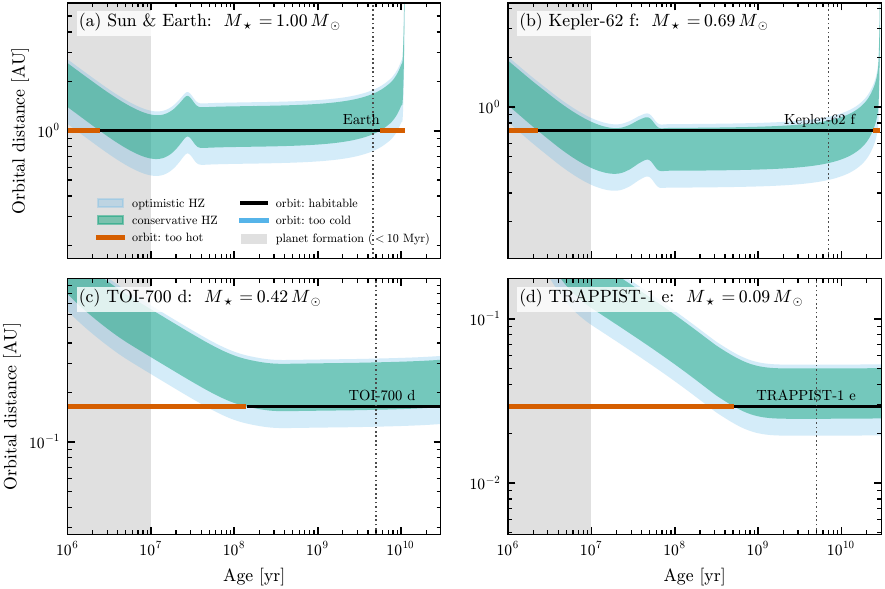}
\caption{Evolution of the optimistic HZ (light shading) and the conservative HZ (dark shading) for four hosts. Each track is scaled to the observed luminosity of the host. The orbit of each planet is coloured by its state: orange inside the inner edge, black inside the HZ and blue beyond the outer edge. Grey shading marks the formation period ($<10$~Myr), and the dotted line marks the present age.}\label{fig:examples}
\end{figure}

Fig.~\ref{fig:examples} illustrates the evolution of the HZ and the orbital positions of four representative planets around stars of different masses. For the Sun, the inner HZ boundary gradually moves outward during the main-sequence phase. As a result, the conservative habitable window of Earth ends at a stellar age of 5.6~Gyr, corresponding to approximately 1.03--1.06~Gyr from the present in all three stellar grids.

The evolutionary behaviour is different around lower-mass stars. During the first few hundred million years, the HZ around TOI-700 and TRAPPIST-1 moves inward as their host stars contract and become less luminous. Consequently, TOI-700~d and TRAPPIST-1~e initially receive stellar fluxes above the runaway-greenhouse limit, even though both planets lie within the HZ today.

\begin{figure}
\centering
\includegraphics[width=\textwidth]{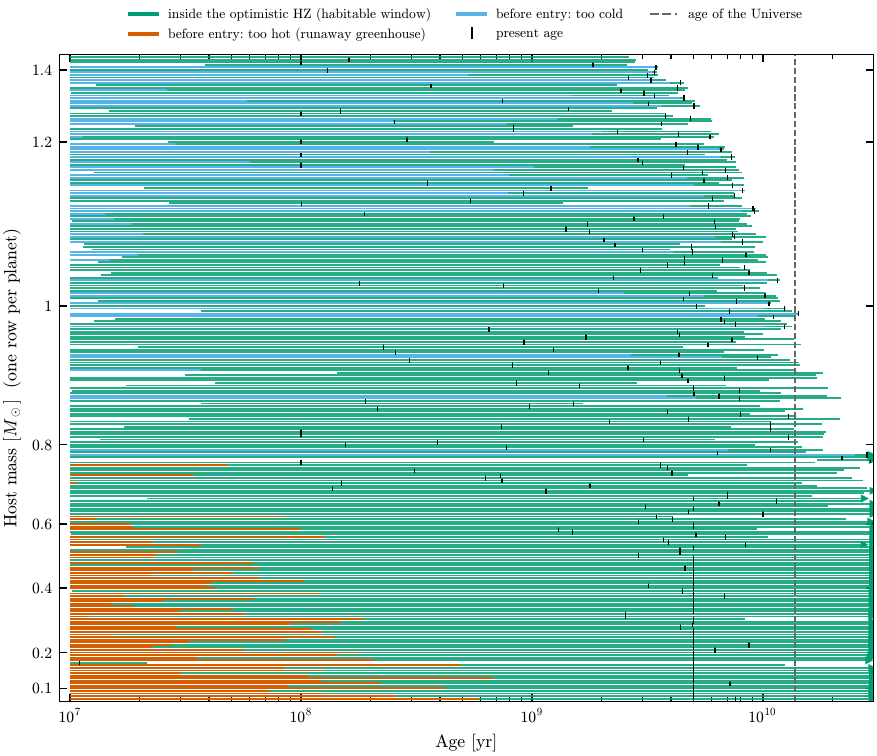}
\caption{Habitable windows of the 252 planets in the optimistic HZ today, with one row per planet, sorted by host mass. Green marks time inside the optimistic HZ. Orange and blue mark time before entry, spent inside the inner edge or beyond the outer edge. Ticks mark the present age, and arrows mark windows that are still open at the end of the track.}\label{fig:windows}
\end{figure}

\begin{table}
\centering
\caption{Window classes of the 168 planets in the conservative HZ today (PARSEC), given as numbers and as percentages of each spectral type. The last column gives the remaining time in the conservative HZ. Windows still open at the end of the track are counted at their track-end value.}\label{tab:classes}
\begin{tabular}{lrrrrl}
\toprule
Host type & $N$ & From formation & Hot start & Cold start & Remaining time, median (16th--84th percentile) \\
\midrule
F & 18 & 6 (33\%) & 0 (0\%) & 12 (67\%) & 1.0 (0.2--3.1) Gyr \\
G & 76 & 40 (53\%) & 0 (0\%) & 36 (47\%) & 2.7 (0.8--7.1) Gyr \\
K & 34 & 20 (59\%) & 7 (21\%) & 7 (21\%) & 10.3 (0.5--22.0) Gyr \\
M & 40 & 2 (5\%) & 38 (95\%) & 0 (0\%) & open at track end for 36 (90\%) \\
\bottomrule
\end{tabular}
\end{table}

\begin{figure}
\centering
\includegraphics[width=0.6\textwidth]{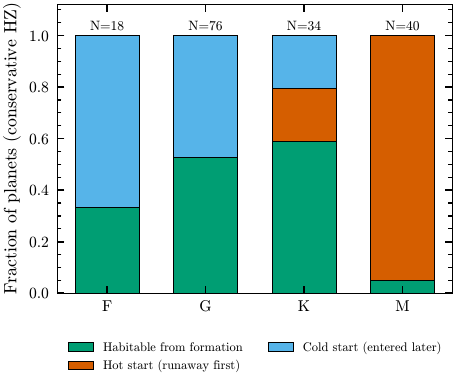}
\caption{Fraction of planets in each window class, by host spectral type, for the planets in the conservative HZ today.}\label{fig:classes}
\end{figure}

Fig.~\ref{fig:windows} shows the evolutionary windows of all 252 planets, while Table~\ref{tab:classes} and Fig.~\ref{fig:classes} summarize the classifications of the 168 planets currently within the conservative HZ. The results show a clear dependence on host spectral type. Among the 40 planets orbiting M dwarfs, 38 (95\%) began inside the runaway-greenhouse boundary and therefore experienced a hot start. This fraction decreases to 7 of 34 planets (21\%) around K dwarfs. None of the planets around F or G stars experienced a hot start. Instead, 67\% of the F-star planets and 47\% of the G-star planets initially lay beyond the outer HZ boundary and entered the HZ later during stellar evolution.

\begin{figure}
\centering
\includegraphics[width=\textwidth]{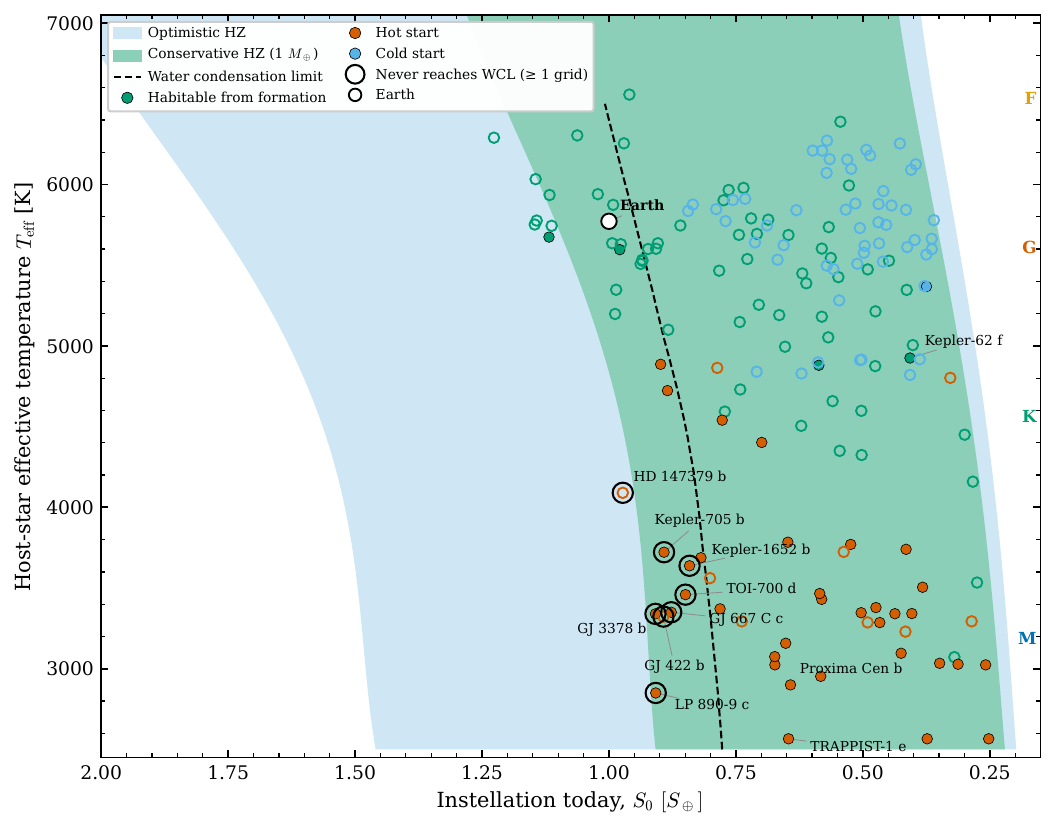}
\caption{The 168 planets currently in the conservative HZ, in the plane of present-day instellation and host-star effective temperature, coloured by evolutionary class (habitable from formation, hot start, cold start). Filled symbols are small planets ($R_p<2.5\,\Rearth$, or $M_p<10\,\Mearth$ when no radius is available); open symbols are larger planets. Black rings mark the eight planets that never reach the WCL in at least one stellar grid (Table~\ref{tab:wcl}). Shaded regions show the optimistic and conservative HZ of \citet{Kopparapu2014} and the dashed curve the WCL of \citet{Turbet2023}; approximate spectral-type ranges are indicated at the right. Earth is shown for reference.}\label{fig:map}
\end{figure}

These results show that the evolutionary history of the HZ differs substantially across stellar types, with M-dwarf planets more likely to begin in a high-flux environment and many F- and G-star planets entering the HZ only after their formation. Figure~\ref{fig:map} summarizes these outcomes in the plane of present-day instellation and host-star effective temperature: the hot starts are concentrated at the low effective temperatures of the M dwarfs, and the planets that never reach the WCL in at least one stellar grid (Table~\ref{tab:wcl}) cluster near the condensation limit.

\subsection{Hot-start durations and remaining habitable lifetimes}\label{sec:res_hot}
\begin{figure}
\centering
\includegraphics[width=0.6\textwidth]{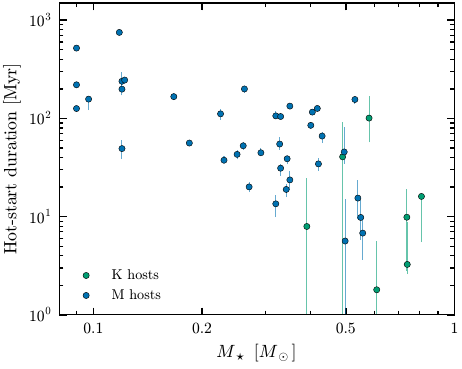}
\caption{Hot-start duration of the planets in the conservative HZ today that began inside the inner edge. Bars show the 16th--84th percentile range from the uncertainties in stellar mass and [Fe/H]. Bars that reach the lower axis mean that some Monte Carlo draws give no hot start.}\label{fig:hot}
\end{figure}

The 38 M-dwarf planets that experienced a hot start remained inside the runaway-greenhouse boundary for periods ranging from 6 to 752~Myr. Their median hot-start duration is 61~Myr, with a 16th--84th percentile range of 20--199~Myr (Fig.~\ref{fig:hot}).

The longest hot-start durations occur around the lowest-mass stars, where pre-main-sequence contraction takes longer. LP~890-9~c has the longest duration, with 752~Myr in PARSEC compared with 519 and 538~Myr in MIST and BHAC15, respectively. The corresponding durations for TRAPPIST-1~e are 521~Myr in PARSEC and 374~Myr in BHAC15, while Proxima~Cen~b has durations of 246~Myr in PARSEC and 172 and 175~Myr in MIST and BHAC15. The median relative uncertainty arising from stellar mass and metallicity is 11\%. The seven hot-start planets around K dwarfs experience considerably shorter durations, with a median of 10~Myr.

\begin{figure}
\centering
\includegraphics[width=0.6\textwidth]{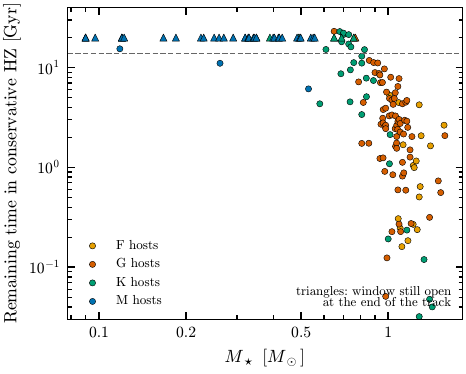}
\caption{Remaining time in the conservative HZ. Triangles mark windows that are still open at the end of the track, and the dashed line marks the age of the Universe.}\label{fig:remaining}
\end{figure}

The remaining habitable time also varies with host mass (Fig.~\ref{fig:remaining}). In general, it decreases as stellar mass increases. For F-star planets, the median remaining time in the conservative HZ is 1.0~Gyr, while for G-star planets it is 2.7~Gyr. This shorter duration reflects the gradual increase in stellar luminosity during the main sequence, which moves the inner HZ boundary outward and eventually beyond the planetary orbit.

For planets around lower-mass stars, the remaining habitable windows are generally much longer. In 90\% of the M-dwarf planets, the habitable window remains open at the end of the evolutionary tracks. When calculating the median remaining time, we included the available duration of windows that remain open at the end of a track. Consequently, the reported medians for these groups represent lower limits rather than complete estimates of their habitable lifetimes.

The optimistic HZ shows the same general pattern, although its wider boundaries result in longer habitable windows. The median remaining times are 1.8, 3.6 and 14.0~Gyr for planets around F, G and K stars, respectively. For M-dwarf planets, 91\% of the windows remain open at the end of the evolutionary tracks (Fig.~\ref{fig:Aopt}).

\subsection{Dependence on the stellar evolutionary model}\label{sec:res_models}
\begin{figure}
\centering
\includegraphics[width=\textwidth]{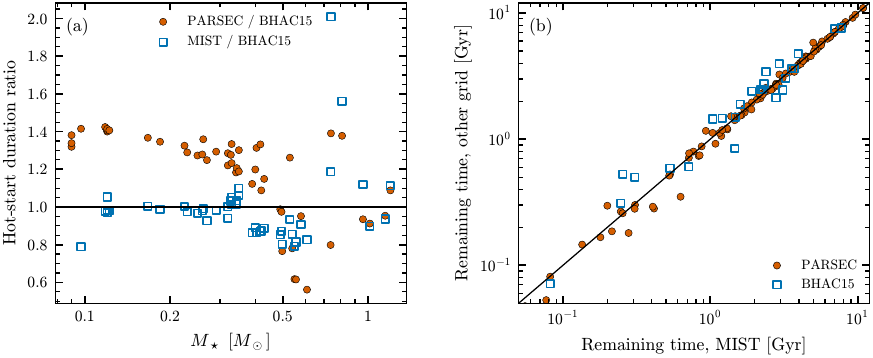}
\caption{Dependence on the stellar grid, at solar metallicity. (a) Hot-start duration with PARSEC and MIST, relative to BHAC15. (b) Remaining time in the conservative HZ with PARSEC and BHAC15, against MIST. The line marks equality.}\label{fig:models}
\end{figure}

The hot-start durations and remaining habitable times discussed above were calculated using PARSEC as the baseline model. Fig.~\ref{fig:models} compares these quantities across the three stellar grids at solar metallicity.

MIST and BHAC15 produce similar hot-start durations, with a median ratio of 0.98 and an interquartile range of 0.88--1.00. PARSEC generally predicts longer durations, with median ratios of 1.29 (1.20--1.34) relative to BHAC15 and 1.31 (1.18--1.40) relative to MIST. This difference is most apparent for host stars below approximately 0.45~$\Msun$. For early-M and K stars, the ratios are generally close to or below unity.

For individual M-dwarf planets, the median spread in hot-start duration among the three grids is 32\%, with an interquartile range of 27--41\% (Fig.~\ref{fig:Aplanet}). Despite these differences in duration, the overall classifications remain largely consistent. PARSEC and MIST assign the same habitable-window class to 95\% of the 165 planets covered by both grids. The eight planets with different classifications orbit G and K stars close to an HZ boundary. Among M-dwarf planets, 95\% are classified as hot starts in both grids.

In contrast to the hot-start durations, the remaining habitable times are generally consistent between the stellar models. For the 96 planets whose habitable windows close within both PARSEC and MIST, the median ratio of the remaining time predicted by PARSEC to that predicted by MIST is 0.98 (0.94--1.03). The corresponding median ratio between PARSEC and BHAC15 is 0.90 (0.82--1.07), although only 26 planets have windows that close within the BHAC15 evolutionary tracks.

\begin{figure}
\centering
\includegraphics[width=0.6\textwidth]{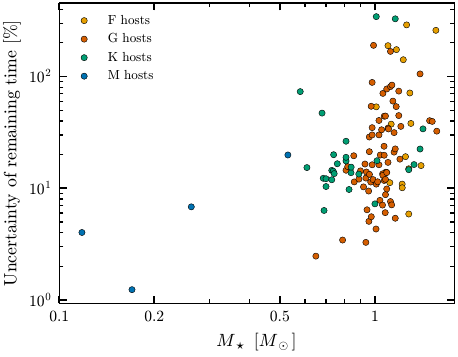}
\caption{Relative uncertainty of the remaining time in the conservative HZ due to stellar mass and [Fe/H], for windows that close before the end of the track. The relative uncertainty is half the 16th--84th percentile range divided by the median.}\label{fig:mc}
\end{figure}

The differences between stellar grids are also larger than the uncertainties arising from stellar mass and metallicity for the hot-start durations, for which the median relative uncertainty is 11\%. For the remaining habitable time, the median relative uncertainty is 16\%, with an interquartile range of 11--36\% (Fig.~\ref{fig:mc}). It exceeds 100\% for some F- and G-star planets whose habitable windows are predicted to close relatively soon after the present age.

\subsection{Agreement with the Henry et al. (2026) catalog}\label{sec:res_valid}
\begin{figure}
\centering
\includegraphics[width=\textwidth]{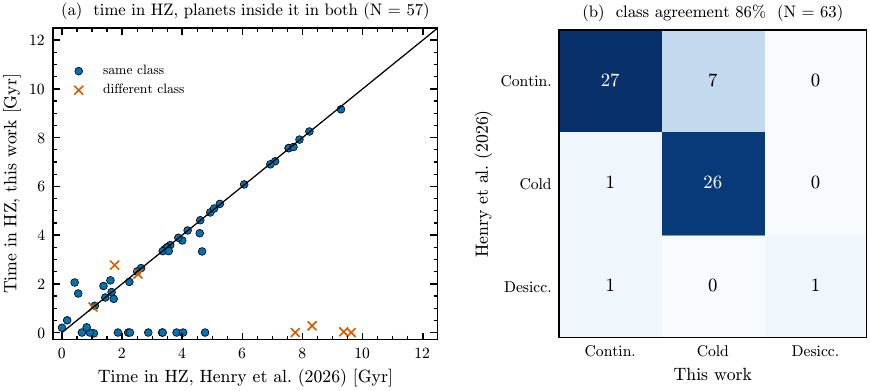}
\caption{Comparison with \citet{Henry2026} for 63 FGK planets, using their ages, masses and [Fe/H]. (a) Time spent in the HZ up to the present age, for the 57 planets inside it in both studies. Crosses mark planets with different classes. (b) Confusion matrix of window classes.}\label{fig:henry}
\end{figure}

Using the stellar parameters adopted by \citet{Henry2026}, our habitable-window classifications agree for 54 of the 63 planets in common, corresponding to an agreement of 86\% and Cohen's $\kappa$ of 0.73 (95\% bootstrap confidence interval 0.56--0.88; Fig.~\ref{fig:henry}). According to the interpretation of \citet{LandisKoch1977}, this represents substantial agreement between the two catalogs.

Seven of the nine differences involve planets classified as continuously habitable by \citet{Henry2026} but as cold starts in our analysis. These planets were located just beyond the outer HZ boundary during the first 100~Myr of their evolution. Their classifications are therefore sensitive to small differences in the early stellar luminosity. The most likely explanation is the difference introduced by anchoring our evolutionary tracks to the observed stellar luminosities.

For the 57 planets that lie within the HZ today in both studies, the difference in the calculated time spent in the HZ has a median of $-0.01$~Gyr and a median absolute difference of 0.20~Gyr. Fifteen of these planets entered the HZ less than 50~Myr ago in our calculations. Their current positions are therefore close to the outer HZ boundary, making their estimated entry times particularly sensitive to the adopted stellar parameters and evolutionary tracks.

We also repeated the comparison using the stellar masses and metallicities listed in the NASA Exoplanet Archive instead of the values adopted by \citet{Henry2026}, for the 62 of these planets with the required archive parameters (one planet lacks a listed archive mass or metallicity). In this case, the classification agreement decreases to 71\%, with $\kappa=0.47$ (Fig.~\ref{fig:Ahenry}). This difference indicates that the stellar input parameters, rather than the classification method itself, account for much of the disagreement between the two catalogs.

\subsection{Onset of primordial ocean condensation}\label{sec:res_wcl}
The hot-start histories raise the question of whether these planets, after initially experiencing high stellar fluxes, eventually receive sufficiently low fluxes to form surface oceans.

\begin{figure}
\centering
\includegraphics[width=\textwidth]{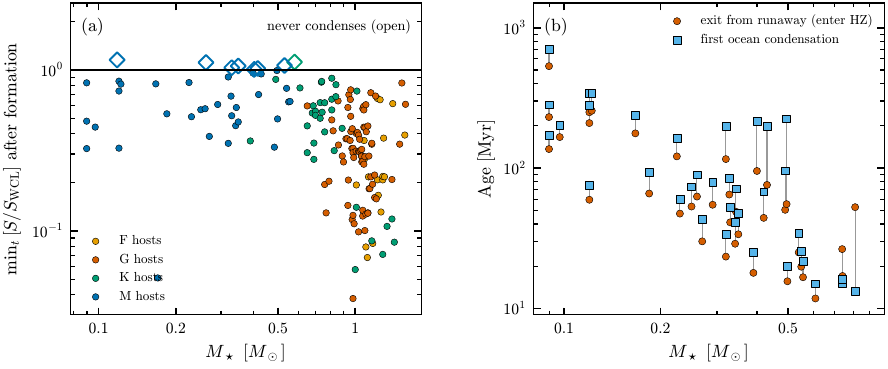}
\caption{(a) Minimum flux after formation relative to the WCL (PARSEC). Open diamonds mark planets that never condense an ocean. (b) Ages at which hot-start planets enter the HZ (circles) and first fall below the WCL (squares).}\label{fig:wcl}
\end{figure}

Of the 168 planets currently within the conservative HZ, six never receive a stellar flux below the WCL in any of the three evolutionary grids (Table~\ref{tab:wcl}; Fig.~\ref{fig:wcl}a). Five of these planets orbit M dwarfs, while one orbits a K dwarf. Four are small planets. Their minimum stellar fluxes after formation remain 1--15\% above the WCL.

One of these planets, LP~890-9~c \citep{Delrez2022}, was also identified by \citet{Turbet2023} as a potential case in which a primordial ocean may never have formed. Two additional planets, TOI-700~d \citep{Gilbert2020} and Kepler-1652~b, lie within 2\% of the WCL and fail to reach it only in the PARSEC calculations. For TOI-700~d, the minimum flux relative to the WCL is 1.02 in PARSEC, 0.98 in MIST and 0.99 in BHAC15. Thus, its ability to condense a primordial ocean depends on the adopted stellar evolutionary model and age, consistent with the findings of \citet{Turbet2023}.

The other planets discussed by \citet{Turbet2023}, including TOI-700~e, K2-3~d, K2-72~e, GJ~273~b and Teegarden's Star~b, currently receive fluxes above our conservative inner HZ boundary and are therefore not included in Table~\ref{tab:wcl}. Their minimum fluxes remain between 1.28 and 1.63 times the WCL, indicating that they also fail to reach the condensation threshold in our calculations.

For the 37 hot-start planets that eventually receive fluxes below the WCL in PARSEC, the first ocean could form a median of 22~Myr after they enter the HZ. The 16th--84th percentile range is 6--82~Myr, and the median condensation age is 76~Myr (Fig.~\ref{fig:wcl}b). The condensation ages predicted by PARSEC are also later, by a median of 18\% compared with BHAC15 and 23\% compared with MIST.

\begin{table}
\centering
\caption{Planets in the conservative HZ today that do not reach the WCL in at least one of the three stellar evolutionary grids. $S_\mathrm{min}/S_\mathrm{WCL}$ is the lowest ratio of the flux to the WCL after formation, for each grid. A value of 1 or more means that no ocean can condense. The upper part lists planets that never condense in all three grids. The lower part lists planets that never condense in one grid only. Masses from radial velocities are minimum masses.}\label{tab:wcl}
\begin{tabular}{lrrrrrrr}
\toprule
 & & & & & \multicolumn{3}{c}{$S_\mathrm{min}/S_\mathrm{WCL}$} \\
Planet & $M_\star$ ($\Msun$) & $\Teff$ (K) & $S_0$ ($\Searth$) & $R_p$ or $M_p$ & PARSEC & MIST & BHAC15 \\
\midrule
LP 890-9 c & 0.118 & 2850 & 0.908 & 1.37 $\Rearth$ & 1.152 & 1.151 & 1.152 \\
GJ 3378 b & 0.262 & 3340 & 0.908 & 2.3 $\Mearth$ & 1.109 & 1.090 & 1.085 \\
GJ 667 C c & 0.330 & 3350 & 0.877 & 3.8 $\Mearth$ & 1.030 & 1.008 & 1.028 \\
GJ 422 b & 0.350 & 3323 & 0.893 & 11.1 $\Mearth$ & 1.056 & 1.116 & 1.046 \\
Kepler-705 b & 0.530 & 3722 & 0.892 & 2.11 $\Rearth$ & 1.063 & 1.045 & 1.050 \\
HD 147379 b & 0.580 & 4090 & 0.973 & 21.6 $\Mearth$ & 1.117 & 1.104 & 1.110 \\
\midrule
Kepler-1652 b & 0.404 & 3638 & 0.841 & 1.60 $\Rearth$ & 1.005 & 0.984 & 0.981 \\
TOI-700 d & 0.417 & 3459 & 0.849 & 1.15 $\Rearth$ & 1.018 & 0.983 & 0.991 \\
\bottomrule
\end{tabular}
\end{table}

\subsection{Water loss during the hot start}\label{sec:res_water}
If a planet cannot yet condense a surface ocean, its water remains primarily in the atmosphere, where it may be exposed to atmospheric escape. We estimated the potential water loss during the hot-start phase for the 45 planets in our sample that experienced this evolutionary stage.

\begin{figure}
\centering
\includegraphics[width=\textwidth]{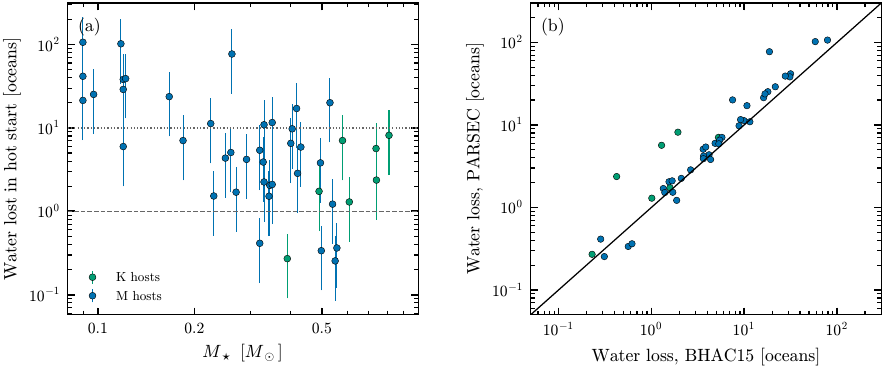}
\caption{(a) Upper estimate of the water lost during the hot start, from energy-limited escape ($\epsilon=0.15$; bars show $\epsilon=0.05$--0.30). Dashed and dotted lines mark 1 and 10 Earth oceans. (b) The same quantity with PARSEC against BHAC15.}\label{fig:water}
\end{figure}

Using the energy-limited escape model, we obtained a median upper estimate of 5.7 Earth oceans of water lost during the hot start, with a 16th--84th percentile range of 1.5--25 oceans (Fig.~\ref{fig:water}). For the 35 small planets, the median estimate is 6.0 Earth oceans. These estimates are most physically meaningful for the small, likely terrestrial planets; for the ten larger planets the Earth-ocean equivalents should be read only as a measure of the integrated hydrogen-escape capacity rather than the loss of a surface ocean. The estimated loss exceeds one Earth ocean for 89\% of the hot-start planets and ten Earth oceans for 33\%.

The largest estimated losses occur for TRAPPIST-1~e (107 Earth oceans), LP~890-9~c (102), GJ~3378~b (77), TRAPPIST-1~f (42) and Proxima~Cen~b (39). For the 42 planets covered by all three stellar grids, the median estimated losses are 5.2 Earth oceans with PARSEC, 4.3 with MIST and 3.7 with BHAC15. The fraction of these planets with estimated losses exceeding one Earth ocean is 88\% with PARSEC and MIST and 86\% with BHAC15.

For a median planet, approximately 6\% of the total XUV energy received up to the present age arrives during its hot-start phase. Although this fraction represents a relatively small part of the total exposure, it occurs during a period when the planet may lack a stable surface ocean and its atmosphere may contain substantial amounts of water vapour.

\subsection{Stellar evolution versus climate prescription}\label{sec:res_climate}
\begin{figure}
\centering
\includegraphics[width=0.6\textwidth]{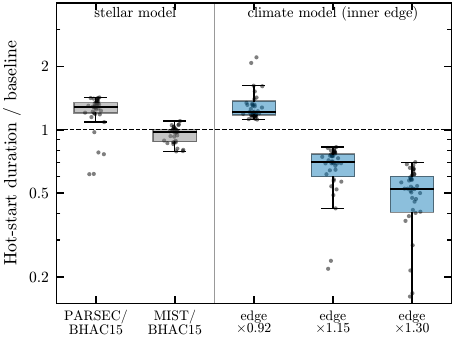}
\caption{Hot-start duration relative to the baseline, for a change of stellar grid (left) and of inner-edge flux (right). Only hot starts longer than 5~Myr are shown.}\label{fig:climate}
\end{figure}

The estimated water losses and ocean-condensation ages depend on the duration of the hot-start phase. This duration is determined not only by the stellar evolutionary model but also by the adopted position of the inner HZ boundary. Fig.~\ref{fig:climate} compares the effects of changing the stellar grid with those of changing the inner-edge flux.

For the 43 planets with hot-start durations longer than 5~Myr, multiplying the inner-edge flux by 0.92, 1.15 and 1.30 changes the median hot-start duration by factors of 1.22, 0.70 and 0.53, respectively. Even when the inner-edge flux is increased by a factor of 1.30, 91\% of these planets still begin inside the inner boundary.

This result indicates that the occurrence of hot starts is relatively robust to the adopted climate prescription. However, their durations can change substantially when the inner HZ boundary is shifted. Consequently, the estimated water losses, which depend directly on the duration of the hot-start phase, are also sensitive to the climate model and should be interpreted as model-dependent upper estimates.

\subsection{Robustness and sensitivity tests}\label{sec:res_robust}
We performed additional tests to examine how the main results depend on the assumptions and numerical choices used in our analysis. Table~\ref{tab:robust} summarizes these tests. Changing the age resolution or the interpolation of the stellar tracks has a negligible effect on the results. In particular, increasing the age grid from the baseline of 2600 points to 6000 points changes the calculated exit ages by less than 0.4\%.

The assumed formation time has a greater influence on the classification of planets located close to an HZ boundary. When the formation time is changed to 3 or 30~Myr, up to 29\% or 15\% of the classifications change, respectively. Nevertheless, the fraction of M-dwarf planets experiencing hot starts remains between 80\% and 98\%, while the fraction of F-star planets experiencing cold starts remains between 61\% and 67\% (Fig.~\ref{fig:Atform}).

The G-star cold-start fraction is more sensitive to the assumed formation time, ranging from 24\% to 47\%. Its highest value occurs when the formation time is set to 10~Myr, which is close to the pre-main-sequence luminosity minimum of a solar-mass star in the PARSEC grid (Fig.~\ref{fig:examples}a). Therefore, the classification fractions for G-star planets should be interpreted in the context of this dependence.

Restricting the sample to the 131 planets around single stars that currently lie within the conservative HZ produces only small changes in the overall hot-start and cold-start fractions. Among the 40 small planets in the conservative HZ, all 31 planets around M dwarfs experienced hot starts. The same is true for four of the six small planets around K dwarfs.

Overall, these tests show that the main trends, particularly the high frequency of hot starts around M dwarfs and cold starts around F stars, remain present under the alternative assumptions considered here.

\begin{table}
\centering
\caption{Sensitivity tests.}\label{tab:robust}
\begin{tabular}{p{0.38\textwidth}p{0.52\textwidth}}
\toprule
Test & Effect \\
\midrule
Remove one PARSEC mass track & Median change 1--9\% in hot-start duration and 0--14\% in remaining time \\
Age grid of 6000 instead of baseline 2600 points & Exit ages change by less than 0.4\% \\
Formation at 3 or 30~Myr & 29\% or 15\% of classes change; M-dwarf hot-start fraction 80--98\% \\
Orbit-averaged flux ($e>0.1$) & 11 of 84 planets change class or HZ membership \\
Single-star hosts only & M-dwarf hot-start fraction 97\%; F-star cold-start fraction 64\% \\
MIST instead of PARSEC & Class agreement 95\%; median remaining-time ratio 0.98 \\
\bottomrule
\end{tabular}
\end{table}

\section{Discussion}\label{sec:discussion}

\subsection{Comparison with previous studies}
Our results are consistent with the extended runaway-greenhouse phases predicted for planets around M dwarfs by \citet{RamirezKaltenegger2014} and \citet{LugerBarnes2015}. The estimated upper limits of several to tens of Earth oceans of water loss are also comparable to their findings. However, calculations using atmospheric escape efficiencies derived from hydrodynamic simulations, such as those applied to TRAPPIST-1 by \citet{Bolmont2017}, demonstrate that the amount of water lost depends strongly on the adopted heating efficiency. Although we tested a range of efficiencies spanning a factor of six, our estimates should still be treated as upper limits.

For planets around FGK stars, our classifications are broadly consistent with those of \citet{Henry2026}. Similarly, the relatively short remaining habitable times calculated for planets around F stars agree with the findings of \citet{WareYoung2025}, who suggested that stars earlier than approximately F3 may be unlikely to maintain a 2-Gyr continuously habitable zone at the time of observation.

Our calculation gives Earth a total residence time of 5.6~Gyr within the conservative HZ, with the habitable window expected to close approximately 1~Gyr from now. For the optimistic HZ, the corresponding total residence time is 9.2~Gyr in PARSEC. The HZ lifetime of 6.3--7.8~Gyr estimated by \citet{Rushby2013}, using a different HZ prescription, falls between these two values. The shorter lifetime obtained with the conservative boundaries is mainly due to the position of the runaway-greenhouse limit adopted by \citet{Kopparapu2014}, which lies relatively close to Earth's orbit.

Our analysis also extends the ocean-condensation study of \citet{Turbet2023}. Their approach compared the stellar flux received at the ZAMS with the WCL using a single stellar evolutionary grid. We instead follow the stellar flux throughout the evolution of each host star and repeat the calculations with three evolutionary grids. This allows us to examine whether a planet reaches the condensation threshold at any point after its formation.

We find that LP~890-9~c never reaches the WCL in any of the three grids, consistent with the possibility raised by \citet{Turbet2023}. In contrast, TOI-700~d lies very close to the threshold, and its outcome depends on the adopted stellar model. We also identify three additional small planets (GJ~3378~b, GJ~667~C~c and Kepler-705~b) and two Neptune-mass planets (GJ~422~b and HD~147379~b) that never reach the WCL in any of the three grids. All these planets lie within 15\% of the condensation limit. Their classifications could therefore change if more accurate stellar parameters or ages become available.

\subsection{Physical origin of the model dependence}
The different levels of agreement between the stellar grids for hot-start durations and remaining habitable times can be understood by considering the evolutionary phases that determine these quantities.

The hot-start duration is controlled by the rate of pre-main-sequence contraction. During this phase, differences in the treatment of convection, stellar opacities and surface boundary conditions can produce substantial differences in the predicted luminosity evolution. These differences are particularly important for low-mass stars \citep{TuchowWright2022}. Magnetic inhibition of convection can further slow stellar contraction, causing magnetic models to reach a given luminosity at a later age \citep{Feiden2016}. Such models could therefore predict even longer hot-start durations. Systematic differences between stellar evolutionary grids are not limited to low-mass stars; for solar-type stars, they correspond to age differences of approximately 20\% \citep{Tayar2022}.

The remaining habitable time, however, is determined by the rate at which the star brightens from its present evolutionary state onwards. Because we anchor each evolutionary track to the observed stellar luminosity, the predicted future evolution depends mainly on the rate of luminosity change rather than on the absolute luminosity offset between models. This rate is similar in PARSEC and MIST, which explains why their remaining habitable-time estimates show much closer agreement.

\subsection{Implications for planetary habitability}
Our results show that most small planets currently located within the HZ of M dwarfs experienced an early hot-start phase lasting tens to hundreds of millions of years. The time required for their atmospheres to cool sufficiently for ocean condensation may extend beyond the time at which they first enter the HZ.

Whether these planets retained enough water to form surface oceans depends on several factors, including their initial water inventories, the XUV activity histories of their host stars and the exchange of water between the atmosphere and planetary interior \citep{TianIda2015,LugerBarnes2015,Bolmont2017}. Therefore, the estimated water losses in this study do not necessarily mean that all hot-start planets became completely dry. Rather, they indicate that their early atmospheric conditions could have substantially altered their initial water inventories.

The six planets that never reach the WCL in any of the three stellar grids are particularly interesting. Within our framework, they are unlikely to have formed surface oceans from their primordial water inventories unless they received additional water later or their actual climate conditions differed from those represented by the three-dimensional simulations of \citet{Turbet2023}.

A different evolutionary history is found for many planets around F and G stars. Most of these planets formed beyond the outer HZ boundary and entered the HZ later as their host stars became more luminous. However, entering the HZ does not necessarily mean that a planet immediately develops conditions suitable for surface liquid water. Planets approaching the HZ from beyond its outer boundary may initially be globally frozen, and their transition to a temperate climate remains uncertain \citep{TuchowWright2023}.

These findings indicate that the complete evolutionary history of a planet should be considered when assessing its potential habitability. Future catalogs of temperate exoplanets, particularly those developed for JWST and upcoming space missions, would benefit from including the time of HZ entry, the duration of any initial hot-start phase and the expected remaining habitable time alongside present-day planetary properties.

\subsection{Limitations and future work}
Several limitations should be considered when interpreting our results. First, the HZ boundaries are based on one-dimensional, cloud-free climate models \citep{Kopparapu2014}, while the WCL is taken from a single three-dimensional climate model developed for Earth-mass planets with steam-dominated atmospheres, most of which are assumed to be in synchronous rotation \citep{Turbet2023}. Applying this limit to larger planets, including two objects in Table~\ref{tab:wcl}, involves an extrapolation.

We also evaluated the WCL using the instantaneous stellar effective temperature, although its original calibration was based on conditions at the ZAMS. We note, however, that no planet in our sample reaches an effective temperature below the 2300~K lower bound of the tabulated WCL at any point in its evolution, so the ocean-condensation results for M-dwarf planets do not rely on extrapolation of the WCL table; only 17 planets around F stars briefly exceed its 6500~K upper bound.

Second, our water-loss estimates are upper limits based on the energy-limited escape model and a generalized stellar XUV evolution history. The model does not account for oxygen drag, diffusion-limited escape or the available planetary water inventory. In addition, only four of the 45 hot-start planets have measured values for both mass and radius. For the remaining planets, one of these quantities had to be estimated using a mass--radius relation. Because the escape rate scales as $R_p^{3}/M_p$, uncertainties in planetary mass and radius directly affect the estimated water loss. The resulting median relative uncertainty is approximately 30\% for the four planets with both quantities measured, but approaches 100\% across the full sample, primarily because the radii of the mass-only planets are uncertain. This reinforces that the individual water-loss values should be read as order-of-magnitude upper limits rather than precise estimates.

Third, we assumed fixed, circular planetary orbits in our baseline calculations. Orbital migration after formation could change the incident stellar flux and shorten or lengthen the duration of the initial high-flux phase. Although we tested the effects of eccentricity using orbit-averaged fluxes, the possible effects of long-term orbital evolution remain outside the scope of this study.

Another limitation concerns the ages of low-mass host stars. Many of these stars do not have reliable age measurements. For such systems, we adopted an age of 5~Gyr when no archive age was available. This uncertainty affects the estimated present position of a host star along its evolutionary track and, consequently, its remaining habitable time. However, it does not directly affect the calculated hot-start duration, which is determined by the early stellar evolution. We verified this quantitatively: varying the assumed present age of the stars without archive ages between 1 and 10~Gyr changes their median hot-start duration by less than 1\%, while their median remaining habitable time changes by 16--20\%.

Finally, the stellar parameters in the NASA Exoplanet Archive come from different observational studies and may have different levels of accuracy. Our comparison with \citet{Henry2026} indicates that differences in the adopted stellar input parameters contribute more to the disagreement between catalogs than differences in the classification method.

Future studies could improve these estimates by incorporating stellar evolutionary models that include magnetic fields and starspots \citep{Feiden2016,Somers2020}. Comparisons with planet-specific three-dimensional climate models would also provide more realistic estimates of the HZ boundaries and ocean-condensation conditions. Better measurements of stellar ages, masses, metallicities and planetary mass--radius properties will further improve estimates of habitable histories and atmospheric water loss.

\section{Conclusions}\label{sec:conclusions}
We investigated the evolutionary habitable-zone histories of 252 known planets around F, G, K and M stars, following their evolution from an age of 10~Myr using three stellar evolutionary grids: PARSEC, MIST and BHAC15. Of these planets, 168 currently lie within the conservative HZ. Our results show that a planet's present-day position within the HZ does not necessarily reflect the conditions it experienced during its early evolution or the time it may remain habitable in the future.

The evolutionary histories differ substantially with host spectral type. Among the planets currently within the conservative HZ, 95\% of those orbiting M dwarfs began inside the runaway-greenhouse boundary, with a median hot-start duration of 61~Myr. In contrast, 67\% of planets around F stars and 47\% around G stars initially lay beyond the outer HZ boundary and entered it later during stellar evolution. The median remaining habitable times for planets around F and G stars are 1.0 and 2.7~Gyr, respectively.

The early high-flux phase also has important implications for planetary water. Six planets in the conservative HZ never receive a sufficiently low stellar flux to reach the WCL in any of the three stellar grids. Four of these are small planets. LP~890-9~c is among the six, while TOI-700~d lies within 2\% of the condensation threshold and its outcome depends on the adopted stellar model. For the 37 hot-start planets that eventually reach the WCL in PARSEC, the first ocean could form a median of 22~Myr after they enter the HZ. Our energy-limited estimates indicate that the potential water loss exceeds one Earth ocean for 89\% of the 45 hot-start planets.

The choice of stellar evolutionary model has its greatest effect on the early stages of planetary evolution. For individual M-dwarf planets, hot-start durations differ by a median of 32\% among PARSEC, MIST and BHAC15, while changes in the adopted inner HZ boundary can produce differences of a similar magnitude. In contrast, the remaining habitable times predicted by PARSEC and MIST show close agreement, with a median ratio of 0.98.

Finally, our habitable-window classifications agree with those of \citet{Henry2026} for 86\% of the 63 FGK planets in common, with Cohen's $\kappa=0.73$. This agreement supports the consistency of our approach and extends the investigation of evolutionary habitable histories to M-dwarf planets, which have received less attention in comparable population-wide catalogs.

Overall, our findings show that stellar evolution influences both the beginning and the end of a planet's habitable window. Accounting for the pre-main-sequence phase, the possibility of primordial ocean formation and the future evolution of the host star provides a more complete assessment of the potential habitability of known exoplanets.

\section*{CRediT authorship contribution statement}
\textbf{Javed Iqbal:} Conceptualization, Methodology, Software, Formal analysis, Investigation, Data downloading, Visualization, Writing original draft. \textbf{Ahmed Waqas Zubairi:} Conceptualization, Supervision, Methodology, Validation, Writing review \& editing.

\section*{Declaration of competing interest}
The authors declare that they have no known competing financial interests or personal relationships that could have appeared to influence the work reported in this paper.

\section*{Funding}
This research did not receive any specific grant from funding agencies in the public, commercial, or not-for-profit sectors.

\section*{Declaration of generative AI and AI-assisted technologies in the writing process}
We used OpenAI ChatGPT to assess and improve the readability of the manuscript, including language editing, sentence structure, and grammar. We reviewed and revised the suggested changes as appropriate and take full responsibility for the content of the publication.

\section*{Data availability}
The planet sample, the per-planet catalog of derived quantities, and all figures are provided in the manuscript and its supplementary materials. The full analysis code has been deposited on Zenodo and will be made publicly available upon acceptance of the manuscript. The stellar evolutionary tracks and NASA Exoplanet Archive data are publicly available from their respective providers

\section*{Acknowledgements}
This research has made use of the NASA Exoplanet Archive, which is operated by the California Institute of Technology under contract with the National Aeronautics and Space Administration as part of the Exoplanet Exploration Program. We thank the PARSEC, MIST and BHAC15 teams for making their stellar evolutionary tracks publicly available. This work made use of NumPy \citep{Harris2020} and Matplotlib \citep{Hunter2007}.

\clearpage
\appendix
\renewcommand{\thefigure}{A\arabic{figure}}
\setcounter{figure}{0}
\section{Supplementary figures}\label{app:figs}
\begin{figure}
\centering
\includegraphics[width=0.6\textwidth]{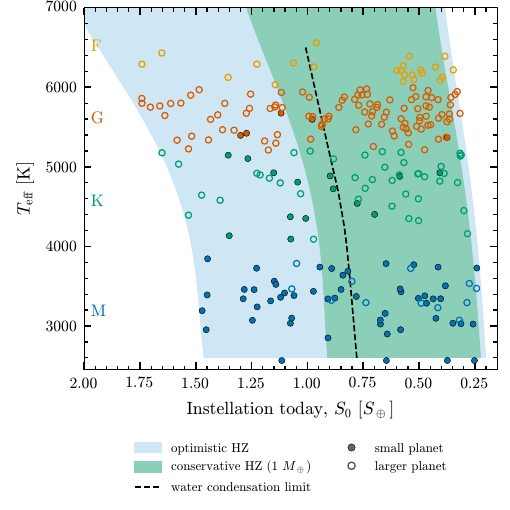}
\caption{Distribution of the planet sample in present-day instellation and host-star effective temperature. The shaded regions show the optimistic and conservative HZ boundaries from \citet{Kopparapu2014}, using the runaway-greenhouse limit for a 1~$\Mearth$ planet. The dashed line represents the WCL from \citet{Turbet2023}. Filled symbols indicate small planets ($R_p<2.5\,\Rearth$, or $M_p<10\,\Mearth$ when no radius is available), while open symbols indicate larger planets. Colours distinguish the host-star spectral types.}\label{fig:Asample}
\end{figure}

Fig.~\ref{fig:Asample} shows the 252 planets in our sample in the plane of present-day instellation and host-star effective temperature, together with the HZ boundaries of \citet{Kopparapu2014} and the WCL of \citet{Turbet2023}. Planets around M dwarfs and cool K dwarfs that currently lie between the WCL and the conservative inner HZ boundary are potential candidates for planets that have never condensed a primordial ocean. However, this classification depends on their complete stellar-flux histories, as discussed in Section~\ref{sec:res_wcl}.

\begin{figure}
\centering
\includegraphics[width=0.6\textwidth]{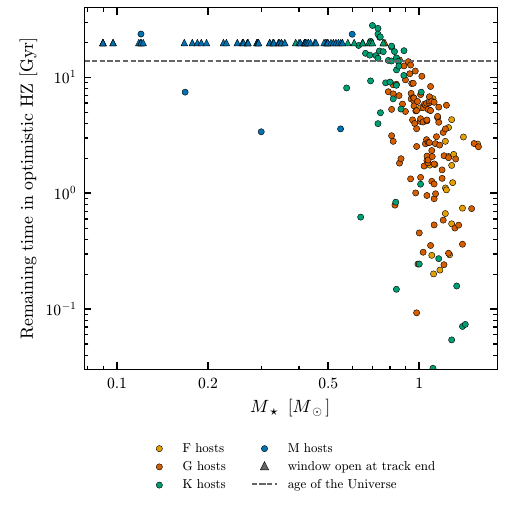}
\caption{Same as Fig.~\ref{fig:remaining}, but for the optimistic HZ and the 251 planets currently within it according to PARSEC (one of the 252 selected planets lies marginally outside the optimistic HZ when its present-day position is evaluated on the anchored PARSEC track rather than from the archive instellation). Triangles indicate windows that remain open at the end of the evolutionary tracks, while the dashed line marks the age of the Universe.}\label{fig:Aopt}
\end{figure}

Fig.~\ref{fig:Aopt} shows the remaining habitable times for planets within the optimistic HZ, providing a comparison with the conservative HZ results presented in Fig.~\ref{fig:remaining}.

\begin{figure}
\centering
\includegraphics[width=\textwidth]{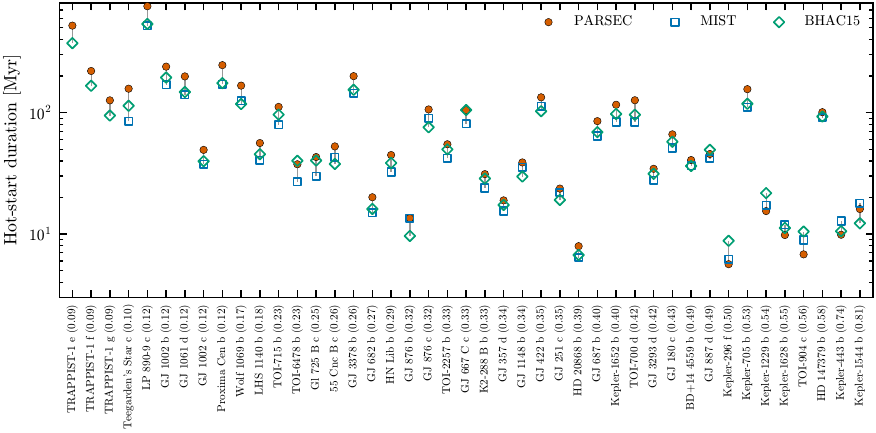}
\caption{Hot-start durations for planets currently within the conservative HZ with PARSEC hot-start durations longer than 5~Myr. Filled circles, squares and diamonds represent PARSEC, MIST and BHAC15, respectively. Grey lines connect the minimum and maximum values for each planet. The planets are ordered by host-star mass, with the mass given in brackets in $\Msun$. MIST does not cover the TRAPPIST-1 planets.}\label{fig:Aplanet}
\end{figure}

Fig.~\ref{fig:Aplanet} compares the hot-start durations predicted by all three stellar grids for individual planets. PARSEC generally predicts longer hot starts for host stars below approximately 0.45~$\Msun$, whereas MIST and BHAC15 produce more similar results.

\begin{figure}
\centering
\includegraphics[width=\textwidth]{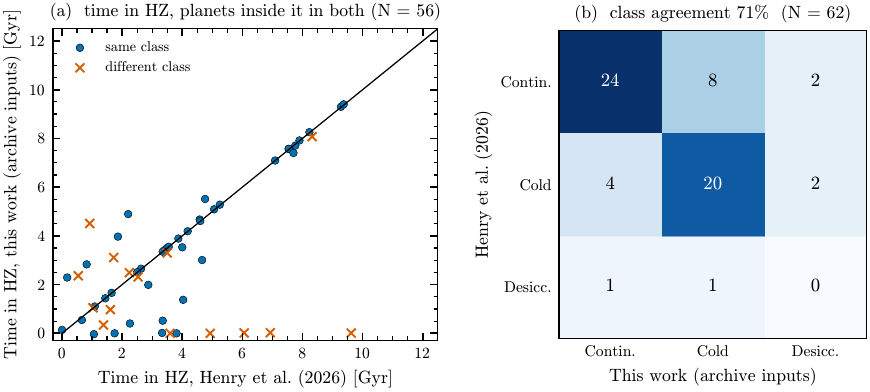}
\caption{Same as Fig.~\ref{fig:henry}, but using stellar masses and [Fe/H] values from the NASA Exoplanet Archive instead of those adopted by \citet{Henry2026}. Panel (a) compares the time spent in the HZ up to the present age, with crosses indicating planets assigned different classifications. Panel (b) shows the confusion matrix of the habitable-window classifications.}\label{fig:Ahenry}
\end{figure}

Fig.~\ref{fig:Ahenry} repeats the comparison with \citet{Henry2026}, using stellar masses and metallicities from the NASA Exoplanet Archive instead of the values adopted in their study. For the 62 planets with available archive values, the classification agreement decreases from 86\% to 71\%, while the differences in HZ residence times become larger. This indicates that the adopted stellar input parameters are an important source of disagreement between the catalogs.

\begin{figure}
\centering
\includegraphics[width=\textwidth]{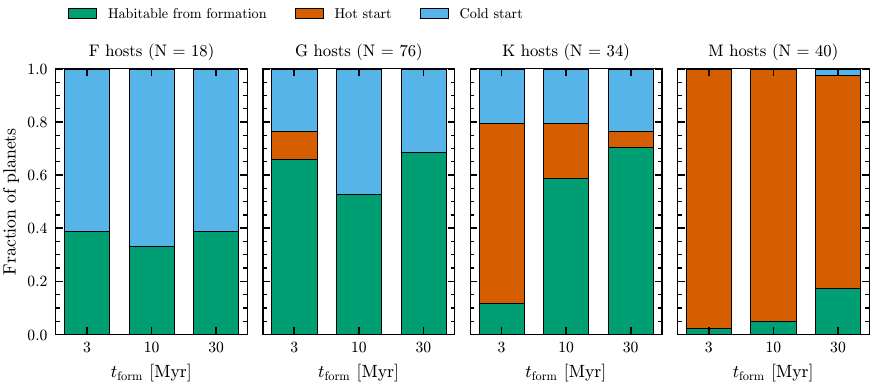}
\caption{Habitable-window classifications of planets currently within the conservative HZ for formation times of 3, 10 (baseline) and 30~Myr, shown separately for each host-star spectral type using PARSEC.}\label{fig:Atform}
\end{figure}

Fig.~\ref{fig:Atform} compares the habitable-window classifications obtained using formation times of 3, 10 and 30~Myr. The high fraction of M-dwarf hot starts and F-star cold starts remains broadly consistent across these assumptions. However, the fractions for G- and K-star planets show greater sensitivity to the assumed formation time, particularly when it falls before, near or after the pre-main-sequence luminosity minimum.

\clearpage
\bibliographystyle{cas-model2-names}
\bibliography{references}

@article{Akeson2013, author={Akeson, R. L. and Chen, X. and Ciardi, D. and others}, title={{The NASA Exoplanet Archive: Data and Tools for Exoplanet Research}}, journal={PASP}, volume={125}, pages={989}, year={2013}, doi={10.1086/672273}}

@article{Baraffe2015, author={Baraffe, I. and Homeier, D. and Allard, F. and Chabrier, G.}, title={{New evolutionary models for pre-main sequence and main sequence low-mass stars down to the hydrogen-burning limit}}, journal={A\&A}, volume={577}, pages={A42}, year={2015}, doi={10.1051/0004-6361/201425481}}

@article{Bohl2026, author={Bohl, A. and Lawrence, L. and Lowry, G. and Kaltenegger, L.}, title={{Probing the Limits of Habitability: A Catalog of Rocky Exoplanets in the Habitable Zone}}, journal={MNRAS}, year={2026}, doi={10.1093/mnras/stag028}}

@article{Bolmont2017, author={Bolmont, E. and Selsis, F. and Owen, J. E. and others}, title={{Water loss from Earth-sized planets in the habitable zones of ultracool dwarfs: implications for the planets of TRAPPIST-1}}, journal={MNRAS}, volume={464}, pages={3728}, year={2017}, doi={10.1093/mnras/stw2578}}

@article{Bressan2012, author={Bressan, A. and Marigo, P. and Girardi, L. and others}, title={{PARSEC: stellar tracks and isochrones with the PAdova and TRieste Stellar Evolution Code}}, journal={MNRAS}, volume={427}, pages={127}, year={2012}, doi={10.1111/j.1365-2966.2012.21948.x}}

@article{ChenKipping2017, author={Chen, J. and Kipping, D.}, title={{Probabilistic Forecasting of the Masses and Radii of Other Worlds}}, journal={ApJ}, volume={834}, pages={17}, year={2017}, doi={10.3847/1538-4357/834/1/17}}

@article{Choi2016, author={Choi, J. and Dotter, A. and Conroy, C. and others}, title={{Mesa Isochrones and Stellar Tracks (MIST). I. Solar-scaled Models}}, journal={ApJ}, volume={823}, pages={102}, year={2016}, doi={10.3847/0004-637X/823/2/102}}

@article{Christiansen2025, author={Christiansen, J. L. and others}, title={{The NASA Exoplanet Archive and Exoplanet Follow-up Observing Program: Data, Tools, and Usage}}, journal={PSJ}, volume={6}, pages={186}, year={2025}, doi={10.3847/PSJ/ade3c2}}

@article{Cohen1960, author={Cohen, J.}, title={{A Coefficient of Agreement for Nominal Scales}}, journal={Educational and Psychological Measurement}, volume={20}, pages={37}, year={1960}, doi={10.1177/001316446002000104}}

@article{Delrez2022, author={Delrez, L. and Murray, C. A. and Pozuelos, F. J. and others}, title={{Two temperate super-Earths transiting a nearby late-type M dwarf}}, journal={A\&A}, volume={667}, pages={A59}, year={2022}, doi={10.1051/0004-6361/202244041}}

@article{Dotter2016, author={Dotter, A.}, title={{MESA Isochrones and Stellar Tracks (MIST) 0: Methods for the Construction of Stellar Isochrones}}, journal={ApJS}, volume={222}, pages={8}, year={2016}, doi={10.3847/0067-0049/222/1/8}}

@article{Engle2024, author={Engle, S. G.}, title={{Living with a Red Dwarf: X-Ray, UV, and Ca II Activity-Age Relationships of M Dwarfs}}, journal={ApJ}, volume={960}, pages={62}, year={2024}, doi={10.3847/1538-4357/ad0840}}

@article{Erkaev2007, author={Erkaev, N. V. and Kulikov, Yu. N. and Lammer, H. and others}, title={{Roche lobe effects on the atmospheric loss from ``Hot Jupiters''}}, journal={A\&A}, volume={472}, pages={329}, year={2007}, doi={10.1051/0004-6361:20066929}}

@article{Feiden2016, author={Feiden, G. A.}, title={{Magnetic inhibition of convection and the fundamental properties of low-mass stars. III. A consistent 10 Myr age for the Upper Scorpius OB association}}, journal={A\&A}, volume={593}, pages={A99}, year={2016}, doi={10.1051/0004-6361/201527613}}

@article{Gallet2017, author={Gallet, F. and Charbonnel, C. and Amard, L. and others}, title={{Impacts of stellar evolution and dynamics on the habitable zone: The role of rotation and magnetic activity}}, journal={A\&A}, volume={597}, pages={A14}, year={2017}, doi={10.1051/0004-6361/201629034}}

@article{Gilbert2020, author={Gilbert, E. A. and Barclay, T. and Schlieder, J. E. and others}, title={{The First Habitable-zone Earth-sized Planet from TESS. I. Validation of the TOI-700 System}}, journal={AJ}, volume={160}, pages={116}, year={2020}, doi={10.3847/1538-3881/aba4b2}}

@article{Harris2020, author={Harris, C. R. and Millman, K. J. and van der Walt, S. J. and others}, title={{Array programming with NumPy}}, journal={Nature}, volume={585}, pages={357}, year={2020}, doi={10.1038/s41586-020-2649-2}}

@article{Henry2026, author={Henry, J. and {von Hippel}, T. and Childs, A. C.}, title={{Precise Stellar Age Constraints and Habitable Zone Evolution in Exoplanet Systems}}, journal={arXiv e-prints, arXiv:2609.01790}, year={2026}}

@article{Hunter2007, author={Hunter, J. D.}, title={{Matplotlib: A 2D Graphics Environment}}, journal={Computing in Science \& Engineering}, volume={9}, pages={90}, year={2007}, doi={10.1109/MCSE.2007.55}}

@article{Kasting1993, author={Kasting, J. F. and Whitmire, D. P. and Reynolds, R. T.}, title={{Habitable Zones around Main Sequence Stars}}, journal={Icarus}, volume={101}, pages={108}, year={1993}, doi={10.1006/icar.1993.1010}}

@article{Kopparapu2013, author={Kopparapu, R. K. and Ramirez, R. and Kasting, J. F. and others}, title={{Habitable Zones around Main-sequence Stars: New Estimates}}, journal={ApJ}, volume={765}, pages={131}, year={2013}, doi={10.1088/0004-637X/765/2/131}}

@article{Kopparapu2014, author={Kopparapu, R. K. and Ramirez, R. M. and SchottelKotte, J. and others}, title={{Habitable Zones around Main-sequence Stars: Dependence on Planetary Mass}}, journal={ApJL}, volume={787}, pages={L29}, year={2014}, doi={10.1088/2041-8205/787/2/L29}}

@article{Kopparapu2016, author={Kopparapu, R. K. and Wolf, E. T. and Haqq-Misra, J. and others}, title={{The Inner Edge of the Habitable Zone for Synchronously Rotating Planets around Low-mass Stars Using General Circulation Models}}, journal={ApJ}, volume={819}, pages={84}, year={2016}, doi={10.3847/0004-637X/819/1/84}}

@article{Kopparapu2017, author={Kopparapu, R. K. and Wolf, E. T. and Arney, G. and others}, title={{Habitable Moist Atmospheres on Terrestrial Planets near the Inner Edge of the Habitable Zone around M Dwarfs}}, journal={ApJ}, volume={845}, pages={5}, year={2017}}

@article{LandisKoch1977, author={Landis, J. R. and Koch, G. G.}, title={{The Measurement of Observer Agreement for Categorical Data}}, journal={Biometrics}, volume={33}, pages={159}, year={1977}, doi={10.2307/2529310}}

@article{LugerBarnes2015, author={Luger, R. and Barnes, R.}, title={{Extreme Water Loss and Abiotic O$_2$ Buildup on Planets Throughout the Habitable Zones of M Dwarfs}}, journal={Astrobiology}, volume={15}, pages={119}, year={2015}, doi={10.1089/ast.2014.1231}}

@article{RamirezKaltenegger2014, author={Ramirez, R. M. and Kaltenegger, L.}, title={{The Habitable Zones of Pre-main-sequence Stars}}, journal={ApJL}, volume={797}, pages={L25}, year={2014}, doi={10.1088/2041-8205/797/2/L25}}

@article{Ribas2005, author={Ribas, I. and Guinan, E. F. and G{\"u}del, M. and Audard, M.}, title={{Evolution of the Solar Activity over Time and Effects on Planetary Atmospheres. I. High-Energy Irradiances (1-1700 {\AA}})}, journal={ApJ}, volume={622}, pages={680}, year={2005}, doi={10.1086/427977}}

@article{Rushby2013, author={Rushby, A. J. and Claire, M. W. and Osborn, H. and Watson, A. J.}, title={{Habitable Zone Lifetimes of Exoplanets around Main Sequence Stars}}, journal={Astrobiology}, volume={13}, pages={833}, year={2013}, doi={10.1089/ast.2012.0938}}

@article{Somers2020, author={Somers, G. and Cao, L. and Pinsonneault, M. H.}, title={{The SPOTS Models: A Grid of Theoretical Stellar Evolution Tracks and Isochrones for Testing the Effects of Starspots on Structure and Colors}}, journal={ApJ}, volume={891}, pages={29}, year={2020}, doi={10.3847/1538-4357/ab722e}}

@article{Tayar2022, author={Tayar, J. and Claytor, Z. R. and Huber, D. and van Saders, J.}, title={{A Guide to Realistic Uncertainties on the Fundamental Properties of Solar-type Exoplanet Host Stars}}, journal={ApJ}, volume={927}, pages={31}, year={2022}, doi={10.3847/1538-4357/ac4bbc}}

@article{TianIda2015, author={Tian, F. and Ida, S.}, title={{Water contents of Earth-mass planets around M dwarfs}}, journal={Nature Geoscience}, volume={8}, pages={177}, year={2015}, doi={10.1038/ngeo2372}}

@article{Truitt2015, author={Truitt, A. and Young, P. A. and Spacek, A. and Probst, L. and Dietrich, J.}, title={{A Catalog of Stellar Evolution Profiles and the Effects of Variable Composition on Habitable Systems}}, journal={ApJ}, volume={804}, pages={145}, year={2015}, doi={10.1088/0004-637X/804/2/145}}

@article{Truitt2020, author={Truitt, A. R. and Young, P. A. and Walker, S. I. and Spacek, A.}, title={{A Flexible Bayesian Framework for Assessing Habitability with Joint Observational and Model Constraints}}, journal={AJ}, volume={159}, pages={55}, year={2020}, doi={10.3847/1538-3881/ab4e93}}

@article{TuchowWright2020, author={Tuchow, N. W. and Wright, J. T.}, title={{A Framework for Relative Biosignature Yields from Future Direct Imaging Missions}}, journal={ApJ}, volume={905}, pages={108}, year={2020}, doi={10.3847/1538-4357/abc556}}

@article{TuchowWright2022, author={Tuchow, N. W. and Wright, J. T.}, title={{Potential Habitability as a Stellar Property: Effects of Model Uncertainties and Measurement Precision}}, journal={ApJ}, volume={930}, pages={78}, year={2022}, doi={10.3847/1538-4357/ac65ea}}

@article{TuchowWright2023, author={Tuchow, N. W. and Wright, J. T.}, title={{The Abundance of Belatedly Habitable Planets and Ambiguities in Definitions of the Continuously Habitable Zone}}, journal={ApJ}, volume={944}, pages={71}, year={2023}, doi={10.3847/1538-4357/acb054}}

@article{Turbet2021, author={Turbet, M. and Bolmont, E. and Chaverot, G. and others}, title={{Day-night cloud asymmetry prevents early oceans on Venus but not on Earth}}, journal={Nature}, volume={598}, pages={276}, year={2021}, doi={10.1038/s41586-021-03873-w}}

@article{Turbet2023, author={Turbet, M. and Fauchez, T. J. and Leconte, J. and others}, title={{Water condensation zones around main sequence stars}}, journal={A\&A}, volume={679}, pages={A126}, year={2023}, doi={10.1051/0004-6361/202347539}}

@article{Valle2014, author={Valle, G. and Dell'Omodarme, M. and Prada Moroni, P. G. and Degl'Innocenti, S.}, title={{Evolution of the habitable zone of low-mass stars. Detailed stellar models and analytical relationships for different masses and chemical compositions}}, journal={A\&A}, volume={567}, pages={A133}, year={2014}, doi={10.1051/0004-6361/201323350}}

@article{Ware2022, author={Ware, A. and Young, P. and Truitt, A. and Spacek, A.}, title={{Continuous Habitable Zones: Using Bayesian Methods to Prioritize Characterization of Potentially Habitable Worlds}}, journal={ApJ}, volume={929}, pages={143}, year={2022}, doi={10.3847/1538-4357/ac5c4e}}

@article{WareYoung2025, author={Ware, A. and Young, P.}, title={{Continuous Habitable Zone Metric for Prioritizing Habitable Worlds Observatory Targets}}, journal={arXiv e-prints, arXiv:2505.20558}, year={2025}}

@article{Watson1981, author={Watson, A. J. and Donahue, T. M. and Walker, J. C. G.}, title={{The dynamics of a rapidly escaping atmosphere: Applications to the evolution of Earth and Venus}}, journal={Icarus}, volume={48}, pages={150}, year={1981}, doi={10.1016/0019-1035(81)90101-9}}

@article{Yang2014, author={Yang, J. and Bou{\'e}, G. and Fabrycky, D. C. and Abbot, D. S.}, title={{Strong Dependence of the Inner Edge of the Habitable Zone on Planetary Rotation Rate}}, journal={ApJL}, volume={787}, pages={L2}, year={2014}, doi={10.1088/2041-8205/787/1/L2}}

@article{Pintr2014, author={Pintr, P. and Pe{\v r}inov{\'a}, V. and Luk{\v s}, A. and Pathak, A.}, title={{Relative stellar occurrence of exoplanets in habitable zones of the main sequence F, G, K stars}}, journal={Planet. Space Sci.}, volume={99}, pages={1}, year={2014}, doi={10.1016/j.pss.2014.06.001}}

@article{Kulikov2006, author={Kulikov, Yu. N. and Lammer, H. and Lichtenegger, H. I. M. and Terada, N. and Ribas, I. and Kolb, C. and Langmayr, D. and Lundin, R. and Guinan, E. F. and Barabash, S. and Biernat, H. K.}, title={{Atmospheric and water loss from early Venus}}, journal={Planet. Space Sci.}, volume={54}, pages={1425}, year={2006}, doi={10.1016/j.pss.2006.04.021}}

\end{document}